%% file: main.tex
\documentclass[11pt]{article}
\input{sections/preamble}

\hypersetup{pdftitle={Closed-walk criteria for equations and inequalities on graphs}}

\title{Closed-walk criteria for equations\\and inequalities on graphs}
\author{Elazar Gershuni\\
\small Technion\\
\texttt{elazarg@gmail.com}}
\date{December 2026}

\begin{document}
\maketitle
\input{sections/abstract}
\input{sections/intro}
\input{sections/transports}
\input{sections/exact}
\input{sections/lax}
\input{sections/closedwalks}
\input{sections/generation}
\input{sections/further}
\input{sections/related}
\appendix
\crefalias{section}{appendix}
\input{sections/formalization}
\bibliographystyle{abbrvnat}
\bibliography{references}
\end{document}

%% file: sections/preamble.tex
\usepackage[T1]{fontenc}
\usepackage[utf8]{inputenc}
\usepackage{lmodern}
\usepackage[a4paper,margin=1in]{geometry}
\usepackage{microtype}
\usepackage{amsmath,amssymb,amsthm,mathtools}
\usepackage{placeins}
\usepackage{booktabs,array,enumitem}
\usepackage{tikz}
\usetikzlibrary{arrows.meta,calc,positioning,decorations.pathreplacing,decorations.pathmorphing,patterns}
\usepackage{caption}
\usepackage{aliascnt}
\usepackage[numbers,sort&compress]{natbib}
\usepackage{xurl}
\usepackage{hyperref}
\usepackage[capitalize,nameinlink]{cleveref}
\definecolor{ink}{HTML}{174D78}
\hypersetup{colorlinks=true,linkcolor=ink,citecolor=ink,urlcolor=ink,
  pdfauthor={Elazar Gershuni}}
\setlist{itemsep=2pt,topsep=5pt,leftmargin=*}

\newtheorem{theorem}{Theorem}[section]
\newaliascnt{proposition}{theorem}
\newtheorem{proposition}[proposition]{Proposition}
\aliascntresetthe{proposition}
\newaliascnt{observation}{theorem}
\newtheorem{observation}[observation]{Observation}
\aliascntresetthe{observation}
\newaliascnt{corollary}{theorem}
\newtheorem{corollary}[corollary]{Corollary}
\aliascntresetthe{corollary}
\theoremstyle{definition}
\newaliascnt{definition}{theorem}
\newtheorem{definition}[definition]{Definition}
\aliascntresetthe{definition}
\newaliascnt{example}{theorem}
\newtheorem{example}[example]{Example}
\aliascntresetthe{example}
\theoremstyle{remark}
\newaliascnt{remark}{theorem}
\newtheorem{remark}[remark]{Remark}
\aliascntresetthe{remark}
\crefname{example}{Example}{Examples}
\crefname{observation}{Observation}{Observations}
\crefname{section}{\S}{\S\S}
\Crefname{section}{\S}{\S\S}
\crefname{subsection}{\S}{\S\S}
\Crefname{subsection}{\S}{\S\S}
\crefname{appendix}{Appendix}{Appendices}
\Crefname{appendix}{Appendix}{Appendices}
\crefname{remark}{Remark}{Remarks}

\input{sections/macros}

%% file: sections/macros.tex
\newcommand{\src}{s}                      
\newcommand{\tgt}{t}                      
\newcommand{\walkto}{\rightsquigarrow}    
\newcommand{\Fib}{F}                      
\newcommand{\Tr}{T}                       
\newcommand{\id}{\mathrm{id}}
\newcommand{\low}{\ell}                   
\newcommand{\upp}{\mu}                    
\newcommand{\least}[1]{\overline{#1}}     
\newcommand{\Bell}{B}                     
\newcommand{\ladj}[1]{#1^{\flat}}         
\newcommand{\R}{\mathbb{R}}
\newcommand{\Z}{\mathbb{Z}}

\newcommand{\units}[1]{#1^{\times}}       
\newcommand{\leancommit}{c9b71c5}
\DeclareMathOperator{\wt}{wt}             

\tikzset{
  vertex/.style={circle,draw,inner sep=1.6pt,minimum size=15pt,font=\small},
  dotv/.style={circle,fill,inner sep=1.3pt},
  hollow/.style={circle,draw,fill=white,inner sep=1.3pt},
  edge/.style={-{Stealth[length=5pt]},semithick},
  walk/.style={edge,decorate,decoration={snake,amplitude=1.1pt,segment length=5pt,
    pre length=1pt,post length=4pt}},   
  tight/.style={-{Stealth[length=5pt]},very thick,ink},
  fiber/.style={line width=0.6pt,gray!70},
  maparrow/.style={-{Stealth[length=4pt]},thin,gray!80!black},
  lbl/.style={font=\footnotesize,text=black},
}

%% file: sections/abstract.tex
\begin{abstract}
Kirchhoff's voltage law, gain-graph balance, and the negative-cycle criterion for difference constraints all characterize global solvability by testing closed walks one at a time. What survives when the edges of a graph carry arbitrary maps? We study assignments of vertex values for which each edge map sends its source value to its target value or, for inequalities, below it.

Two affine loops on the real line show that separate tests can fail: every closed-walk composite sends some value below itself, yet no value satisfies both inequalities. We give conditions under which a value at a vertex extends to a solution exactly when every closed-walk composite there fixes it, for equations, or sends it below itself, for inequalities. For monotone maps of totally ordered sets on finitely many edges, we also characterize solvability by testing cycles jointly at each vertex and compatibility along paths.

Our main result shows how closed walks determine an entire solution. Suppose the graph has finitely many edges and each vertex takes the maximum of its lower bound and the values arriving along incoming edges. Tracing a value back along the edges that attain it leads to a lower bound or to a closed walk. Propagating the bounds and the values on these nonempty closed walks recovers the solution within as many rounds as there are edges. This extends the critical-cycle description of max-plus solutions to arbitrary monotone maps of totally ordered sets, with no continuity assumed.

The theorems were developed with extensive AI assistance and formalized in Lean 4.
\end{abstract}

%% file: sections/intro.tex
\section{Introduction}\label{sec:intro}

In 1847 Kirchhoff observed that the voltage drops across the branches of a circuit come from a
potential at its nodes exactly when they sum to zero around every cycle~\cite{Kirchhoff1847}.
The same sentence is a theorem about signed graphs when ``sum'' is read as a product of
signs~\cite{Harary1953}, and about gain graphs when it is read as a product in a
group~\cite{Zaslavsky1989}. With inequalities in place of equations it is the criterion for
difference constraints behind the Bellman--Ford algorithm~\cite{Bellman1958}, and the
consistency test for schedules with bounded delays~\cite{DechterMeiriPearl1991}. In each case
the constraints are local, one for each edge of a graph, a solution is global, and what determines
whether one exists is a test applied to closed walks.

This paper asks how far that principle goes. We first fix one
vocabulary for all these settings. Put a set
$\Fib_v$ on every vertex $v$ of a directed graph and a map $\Tr_e\colon \Fib_u\to \Fib_v$ on
every edge $e\colon u\to v$; we call this a \emph{transport}. A \emph{section} chooses a point
$x_v\in \Fib_v$ at every vertex so that $\Tr_e(x_u)=x_v$ on every edge, and when the sets are
ordered a \emph{lax section} asks only that $\Tr_e(x_u)\le x_v$. Composing the edge maps along a
closed walk at a vertex $b$ gives a map $\Fib_b\to \Fib_b$, the \emph{holonomy} of the walk,
and the transport is \emph{flat} when every holonomy is the identity. Kirchhoff's edge maps are the translations $x\mapsto x+d_e$ of the real line. A holonomy is
then the translation by the total drop around the walk, and it has a fixed point exactly when
that drop is zero. \Cref{tab:dictionary} translates this vocabulary into four classical
settings.

\begin{table}[tb]
\centering
\small
\renewcommand{\arraystretch}{1.25}
\begin{tabular}{@{}>{\raggedright\arraybackslash}p{0.16\linewidth}>{\raggedright\arraybackslash}p{0.16\linewidth}>{\raggedright\arraybackslash}p{0.17\linewidth}>{\raggedright\arraybackslash}p{0.2\linewidth}>{\raggedright\arraybackslash}p{0.2\linewidth}@{}}
\toprule
This paper & Circuits & Gain graphs & Difference constraints & Program analysis \\
\midrule
fiber $\Fib_v$ & potentials at a node & the gain group & values of a variable &
  sets of states at a control point \\
edge map $\Tr_e$ & add the voltage drop & multiply by the gain & add the weight &
  effect of a statement \\
holonomy & total drop around a closed walk & gain of a closed walk & weight of a closed walk &
  effect of a loop \\
section & potential & switching function & tight potential & \\
flat & voltage law & balanced & all cycles of weight zero & \\
lax section & & & feasible potential & inductive invariant \\
least lax section & & & longest-path distances & least invariant \\
\bottomrule
\end{tabular}
\caption{The vocabulary of this paper in four of its special cases.}
\label{tab:dictionary}
\end{table}

The classical criterion for translations of the real line tests one closed walk at a time. The criterion goes back to the shortest-path literature~\cite{Bellman1958,FordFulkerson1962}.
\begin{theorem}[Difference constraints; classical]\label{thm:classical}
Let $G$ be a directed graph with finitely many edges and a real weight $d_e$ on every edge.
There are real numbers $(x_v)_{v\in V}$ with $x_u+d_e\le x_v$ for every edge $e\colon u\to v$
if and only if no closed walk has positive total weight.
\end{theorem}

A point $p$ is a \emph{pre-fixed point} of a map $h$ if $h(p)\le p$. A translation by $d$ has
a pre-fixed point exactly when $d\le 0$, and then \emph{every} point is pre-fixed. Thus
\cref{thm:classical} asks only whether each closed walk has a pre-fixed point of its own.

For other monotone maps, the same criterion is not enough. Take one vertex with a reset $x\mapsto 10$ and a doubling
$x\mapsto 2x$ on the real line. A walk of doublings fixes $0$, and a walk containing a reset has a
constant composite, which fixes its own value; yet the reset requires $x\ge 10$ and the doubling
$x\le 0$ (\cref{ex:two-loops}). Each closed walk passes at a point of its own, while a solution
must supply one value at the vertex that passes all of them (\cref{obs:propagation}).

\paragraph{Three questions.}
This splits the classical criterion in two. Which values at a vertex pass enough tests to extend
to a solution? And when can the common value be dropped, so that closed walks are tested one at a
time, as for translations? The third question turns the direction around: given a solution,
closed walks are no longer tests but sources, and we ask how they determine its values.
\begin{enumerate}
\item \emph{Which values at one vertex extend to a solution?}
  Suppose $b$ reaches every vertex. A value $p$ at $b$ extends to a solution of the edge
  equations exactly when any two walks from $b$ to the same vertex carry $p$ to the same value.
  Comparing a closed walk with the empty walk tests whether it fixes $p$. These comparisons
  suffice if every vertex has a walk back to $b$ whose map is injective
  (\cref{thm:rooted,prop:returns}). For inequalities, \cref{thm:synchronized} gives
  conditions under which $p$ extends exactly when every closed walk at $b$ sends $p$ to a
  value at or below $p$.
\item \emph{When can closed walks be tested one at a time?}
  For translations, upper bounds can be reversed and equations written as pairs of inequalities,
  so the classical test also handles mixed constraints on finitely many edges
  (\cref{thm:translations}). Where separate tests fail, something must replace them. Keep the
  edge set finite and allow arbitrary monotone maps between chains.
  Then an interval at each vertex takes the place of the single common value: its points must be pre-fixed by every cycle there (a closed walk that repeats no vertex), and
  every path must carry some point of the interval at its start below some point of the interval
  at its end (\cref{thm:residues}).
\item \emph{How can closed walks determine an entire solution?}
  Fix a lower bound at every vertex and consider the \emph{max-equations}, in which each vertex
  takes the maximum of its lower bound and the values arriving along incoming edges. A solution
  is a lax section above the lower bounds in which every value is attained, by its bound or
  along an incoming edge. Given a solution, follow the edges that attain its values backwards.
  These edges are called \emph{tight}. With finitely many edges, the trace reaches a lower bound
  or revisits a vertex on a tight closed walk. For monotone maps on chains, the lower bounds
  and the solution's values on its tight closed walks recover the whole solution in at most
  $|E|$ rounds of propagation (\cref{thm:generation}). This is the main result.
\end{enumerate}
\Cref{tab:summary} collects the criteria and their hypotheses.

\paragraph{Contribution.}
None of the definitions is new. A transport is a functor on the free category of the graph, in
other words a representation of a quiver in sets, and its sections are a limit;
order-preserving transports with their holonomies appear in~\cite{Riess2022}, and sections of
linear quiver representations in~\cite{SeigalHarringtonNanda2022}. Each specialization named
above is classical, and so is the obstruction behind the two-loop example, which linear
programming and constraint satisfaction each know in their own terms
(\cref{sec:closedwalks}).

For the first two questions the interest lies in the hypotheses: we state what each proof uses
and show by examples what cannot be dropped. In places this is less than the classical statements
assume. For instance, for edge labels in a monoid, on a graph in which every edge lies on a closed walk,
flatness forces the labels to be invertible (\cref{cor:switching}).
Our main result, \cref{thm:generation}, answers the third question. It extends to arbitrary
monotone maps on chains the description by critical cycles of
the solutions of max-plus linear equations~\cite{Krivulin2006,ButkovicSchneiderSergeev2012}, and
of the solution when unique~\cite{Serafini2006,PozzaSiconolfi2021}; convex homogeneous maps,
which need not preserve maxima, have a parallel one~\cite{AkianGaubert2003}. It assumes no continuity, contraction or
completeness, and it bounds the number of rounds by the number of edges, where the least fixed
point of a monotone operator is in general reached only transfinitely. It is a theorem of reconstruction and
comparison: a solution is rebuilt from its own values on its tight closed walks, and lies below
every lax section that is above the lower bounds and dominates the solution on those walks. It does not say which fixed points of holonomies arise from
solutions, which depends on the maps (\cref{sec:further}). Every
theorem, observation, proposition and corollary of
\cref{sec:intro,sec:transports,sec:exact,sec:lax,sec:closedwalks,sec:generation} is formalized in
Lean~4,
and so is every counterexample (\cref{sec:formalization}).

\paragraph{Scope.}
Fibers are sets or ordered sets; field structure enters only in examples and in the convex case
of \cref{thm:residues}, and there is no cohomology beyond sections.
Edge maps are functions; relations are mentioned only in passing. There are no algorithms for
finding solutions and no complexity bounds: \cref{thm:generation} rebuilds a solution in $|E|$
rounds from values that must be supplied, and does not say how to find them.
\Cref{sec:further} outlines results of that kind built on the theory. We assume the reader knows what a partial order and a complete lattice
are~\cite{DaveyPriestley2002}; one remark is addressed to readers who know categories and can
be skipped by the others.

%% file: sections/transports.tex
\section{Transports and sections}\label{sec:transports}

\subsection{Graphs and walks}

A \emph{directed graph} $G=(V,E,\src,\tgt)$ consists of a set $V$ of vertices, a set $E$ of
edges, and two maps $\src,\tgt\colon E\to V$ giving the source and the target of each edge. We
write $e\colon u\to v$ for an edge with source $u$ and target $v$. Loops $e\colon v\to v$ and distinct parallel edges are allowed; algebraists call such a graph a quiver.
Nothing is assumed finite unless we say so.

A \emph{walk} from $u$ to $v$ is a finite sequence $w=e_1e_2\cdots e_k$ of edges, $k\ge 0$,
that can be traversed in order: $\src(e_1)=u$, $\tgt(e_i)=\src(e_{i+1})$ and $\tgt(e_k)=v$.
We write $w\colon u\walkto v$. For $k=0$ this is the \emph{empty walk} at $u$.
A walk $w\colon u\walkto v$ followed by a walk $w'\colon v\walkto z$ is the walk
$ww'\colon u\walkto z$. A \emph{closed walk} at $b$ is a walk $c\colon b\walkto b$, and $b$ is its
\emph{base}. A closed walk may repeat vertices and edges. A \emph{cycle} is a nonempty closed walk
whose edges have pairwise distinct sources, and a \emph{path} is a walk that repeats no vertex,
the empty walks included. A vertex $u$ \emph{reaches} $v$ when
there is a walk from $u$ to $v$; two vertices that reach each other lie in the same
\emph{strongly connected component}.

\subsection{Transports}

\begin{definition}[Transport]\label{def:transport}
A \emph{transport} $\Tr$ on $G$ assigns to every vertex $v$ a set $\Fib_v$, its \emph{fiber},
and to every edge $e$ a map
\[
  \Tr_e\colon \Fib_{\src(e)}\to \Fib_{\tgt(e)},
\]
its \emph{edge map}. The \emph{walk map} of $w=e_1\cdots e_k\colon u\walkto v$ is the composite
in order of traversal,
\[
  \Tr_w=\Tr_{e_k}\circ\cdots\circ \Tr_{e_1}\colon \Fib_u\to \Fib_v ,
\]
and the walk map of an empty walk is the identity. The \emph{holonomy} of a closed walk $c$ at
$b$ is its walk map $\Tr_c\colon \Fib_b\to \Fib_b$.
\end{definition}

Walk maps turn concatenation into composition: $\Tr_{ww'}=\Tr_{w'}\circ \Tr_w$. That is all
the structure there is. The fibers at different vertices need not be related, the edge maps
need not be injective or surjective, and two holonomies at the same base need not commute.
The word \emph{holonomy} comes from geometry, where carrying a vector around a closed curve by parallel
transport may bring it back changed; here it only names the walk map of a closed walk.

\begin{figure}[t]
\centering
\input{figures/transport}
\caption{A transport and its sections. Left: fibers sit over vertices and maps over edges.
Right: the three conditions an edge can impose on a family $x$, with the fibers drawn as
vertical lines. The edge map carries $x_u$ to the hollow point, and $x_v$ must coincide with
it, lie above it, or lie below it. A lax edge and an oplax edge in parallel confine $x_v$ to a
tube.}
\label{fig:transport}
\end{figure}
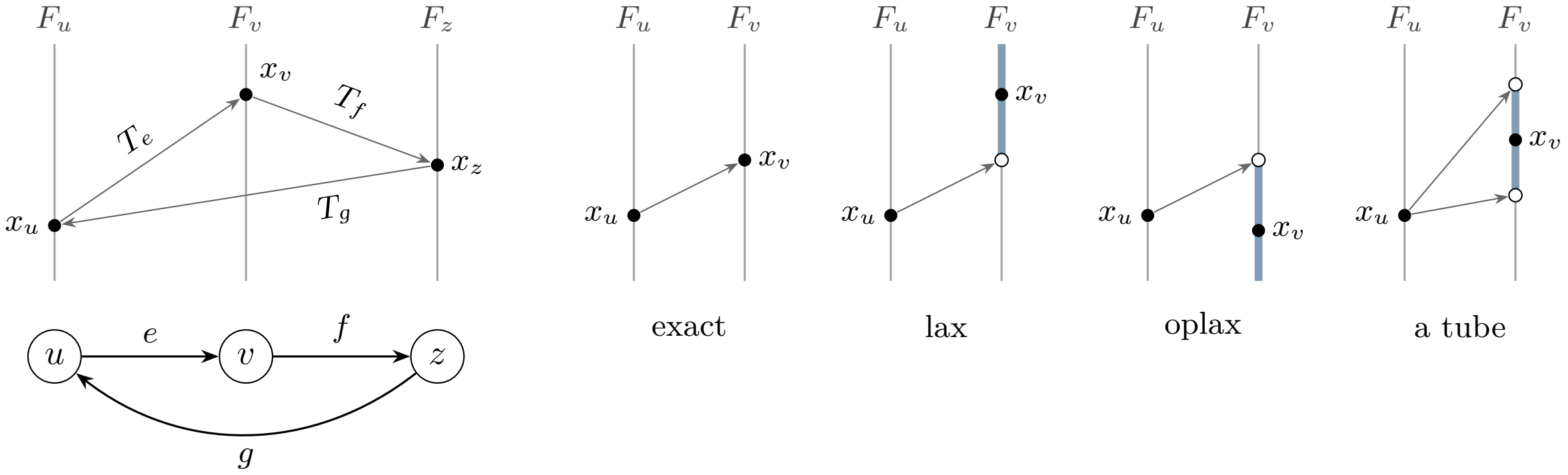

\subsection{Sections}

A \emph{family} $x=(x_v)_{v\in V}$ chooses one point $x_v\in \Fib_v$ in every fiber, with no
condition imposed.

\begin{definition}[Sections]\label{def:sections}
A family $x$ is a \emph{section} of $\Tr$ if
\[
  \Tr_e(x_{\src(e)})=x_{\tgt(e)}\qquad\text{for every edge } e .
\]
When every fiber is partially ordered, $x$ is a \emph{lax section} if
$\Tr_e(x_{\src(e)})\le x_{\tgt(e)}$ for every edge $e$, and an \emph{oplax section} if
$x_{\tgt(e)}\le \Tr_e(x_{\src(e)})$ for every edge $e$.
\end{definition}

A section is at once lax and oplax. A lax section asks every vertex to dominate whatever
arrives along its incoming edges, and an oplax section asks it to stay below.
\Cref{sec:translations} lets each edge choose which of the three conditions it imposes. If an edge
$e$ imposes $\Tr_e(x_u)\le x_v$ and a parallel edge $e'$ imposes $x_v\le \Tr_{e'}(x_u)$, the
value $x_v$ is confined to the interval between the two images of $x_u$, a tube
(\cref{fig:transport}).

We call a transport \emph{monotone} when its fibers are partially ordered and its edge maps are
monotone: $x\le y$ implies $\Tr_e(x)\le \Tr_e(y)$. A \emph{chain} is a partially ordered set
in which any two elements are comparable. For a self-map $h$ of an ordered set, a point
$p$ is a \emph{fixed point} if $h(p)=p$, a \emph{pre-fixed point} if $h(p)\le p$, and a
\emph{post-fixed point} if $p\le h(p)$.

\subsection{Four examples}\label{sec:examples}

The same four examples return throughout the paper.

\begin{example}[Translations]\label{ex:translations}
Let $A$ be an abelian group, written additively, and give every edge a \emph{weight}
$d_e\in A$. Put $\Fib_v=A$ at every vertex and $\Tr_e(x)=x+d_e$. The walk map of a walk is
translation by its weight $\wt(w)=d_{e_1}+\cdots+d_{e_k}$, and a holonomy is translation by the
weight of a closed walk. A section is a function $x\colon V\to A$ with
$x_{\tgt(e)}-x_{\src(e)}=d_e$: the weights are the differences of a \emph{potential}. In an
electrical circuit the $d_e$ are voltage drops, and \emph{Kirchhoff's voltage
law}~\cite{Kirchhoff1847} says that a potential exists exactly when the drops, negated on branches traversed
backwards, sum to zero around every cycle of the circuit. When $A$ is ordered, a lax section satisfies
$x_{\tgt(e)}-x_{\src(e)}\ge d_e$, a system of \emph{difference constraints}.
\end{example}

\begin{example}[Gains]\label{ex:gains}
Let a monoid $M$ act on a set $X$, and give every edge a label $g_e\in M$. Put $\Fib_v=X$
and $\Tr_e(x)=g_e\cdot x$. The walk map of $w=e_1\cdots e_k$ is the action of the \emph{walk
label} $g_w=g_{e_k}\cdots g_{e_1}$. With $M$ a group this is a \emph{gain
graph}~\cite{Zaslavsky1989} or \emph{voltage graph}~\cite{Gross1974}, and with
$M=\{+1,-1\}$ a \emph{signed graph}~\cite{Harary1953}. Taking $X=M$ with $M$ acting on itself
by left multiplication gives the \emph{regular transport} of the labeling; its walk maps are
left multiplications by walk labels, so it loses no information about them.
\Cref{ex:translations} is the case $M=X=A$.
\end{example}

\begin{example}[Affine maps]\label{ex:affine}
Put $\Fib_v=\R$ and $\Tr_e(x)=a_ex+b_e$ with $a_e\ge 0$, or $\Fib_v=[0,\infty]$ with $b_e\ge 0$
as well. A lax section
satisfies $x_{\tgt(e)}\ge a_ex_{\src(e)}+b_e$, a monotone system of linear inequalities with
two variables per inequality~\cite{Shostak1981,CohenMegiddo1994}. Such systems are dual to
flows in \emph{networks with gains}, where an edge multiplies the flow it carries by
$a_e$~\cite{Jewell1962,Truemper1977}. The edge maps no longer commute, and an edge with
$a_e=0$ is a constant map, which forgets its input. Clamping, as in
$\Tr_e(x)=\min(K_e,a_ex+b_e)$, models saturation.
\end{example}

\begin{example}[Program invariants]\label{ex:programs}
Let the vertices be the control points of a program and the edges its statements. Let $\Fib_v$
be the set of all sets of machine states, ordered by inclusion, and let $\Tr_e(S)$ be the set
of states that the statement $e$ can produce from a state in $S$. A lax section gives every
control point a set of states, in such a way that executing a statement from a state in the
set at its source always ends in the set at its target: an \emph{inductive
invariant}~\cite{CousotCousot1977}. The fibers may differ from vertex to vertex, since
different control points may have different variables in scope.
\end{example}

\subsection{Constraints propagate along walks}

The first observation is the reason closed walks matter at all.

\begin{observation}[Propagation]\label{obs:propagation}
Let $x$ be a family and $w\colon u\walkto v$ a walk.
\begin{enumerate}[label=\textup{(\alph*)}]
\item If $\Tr_e(x_{\src(e)})=x_{\tgt(e)}$ on every edge $e$ of $w$, then $\Tr_w(x_u)=x_v$.
\item If $\Tr$ is monotone and $\Tr_e(x_{\src(e)})\le x_{\tgt(e)}$ on every edge of $w$, then
  $\Tr_w(x_u)\le x_v$.
\item If $\Tr$ is monotone and $x_{\tgt(e)}\le \Tr_e(x_{\src(e)})$ on every edge of $w$, then
  $x_v\le \Tr_w(x_u)$.
\end{enumerate}
\end{observation}

\begin{proof}
By induction on the length of $w$; the empty walk is trivial. For \textup{(b)}, if
$w=w'e$ with $w'\colon u\walkto z$ and $e\colon z\to v$, then
$\Tr_w(x_u)=\Tr_e(\Tr_{w'}(x_u))\le \Tr_e(x_z)\le x_v$, using the induction hypothesis and the
monotonicity of $\Tr_e$. Parts \textup{(a)} and \textup{(c)} are the same.
\end{proof}

Applied to a closed walk $c$ at $b$, the observation tells us that the value $x_b$ of a section is
a fixed point of the holonomy $\Tr_c$, that the value of a lax section is a pre-fixed point, and
that the value of an oplax section is a post-fixed point. It tells us more: the \emph{same}
point $x_b$ serves every closed walk at $b$. The whole paper is about the converse.

Three walks out of $b$ show what a transport can ask of a section (\cref{fig:miniatures}).
Every section has $x_v=\Tr_w(x_b)$ for every walk $w\colon b\walkto v$. A single walk only
carries $x_b$ to $x_v$, and choosing $x_v$ meets it. Two walks from $b$ to the same vertex ask
that their maps agree at $x_b$. A closed walk at $b$, compared with the empty walk, asks that
$x_b$ be a fixed point of its holonomy. For lax sections of a monotone transport the equations
become inequalities, and when the fibers have joins only the closed walk still constrains $x_b$.

\begin{figure}[t]
\centering
\input{figures/miniatures}
\caption{Three walks out of a vertex $b$, drawn wavy, and what each asks of a section ($=$)
and of a lax section of a monotone transport ($\le$) by \cref{obs:propagation}. Shaded conditions constrain $x_b$; the
others are met by choosing $x_v$, in \textup{(b)} when $\Fib_v$ has joins.}
\label{fig:miniatures}
\end{figure}

\begin{remark}[For readers who know categories]\label{rem:categories}
The walks of $G$ are the morphisms of the free category on $G$~\cite[\S~II.7]{MacLane1998}, and
a transport is a functor from it to the category of sets, determined by its values on edges.
A section is a cone over this functor with the one-point set as apex, that is, an element of
its limit. For a monotone transport, a functor to ordered sets, a lax section is a lax cone with
the same apex. Nothing below uses this language.
\end{remark}

%% file: figures/transport.tex
\begin{tikzpicture}[x=1cm,y=1cm]
\begin{scope}
  \node[vertex] (u) at (0,0) {$u$};
  \node[vertex] (v) at (1.9,0) {$v$};
  \node[vertex] (z) at (3.8,0) {$z$};
  \draw[edge] (u) -- node[above,lbl] {$e$} (v);
  \draw[edge] (v) -- node[above,lbl] {$f$} (z);
  \draw[edge] (z) to[bend left=38] node[below,lbl] {$g$} (u);
  \foreach \x/\n in {0/u,1.9/v,3.8/z} {
    \draw[fiber] (\x,0.75) -- (\x,3.1);
    \node[lbl,gray!50!black] at (\x,3.35) {$\Fib_{\n}$};
  }
  \node[dotv] (xu) at (0,1.3) {};
  \node[dotv] (xv) at (1.9,2.6) {};
  \node[dotv] (xz) at (3.8,1.9) {};
  \node[lbl,left] at (xu) {$x_u$};
  \node[lbl,above right] at (xv) {$x_v$};
  \node[lbl,right] at (xz) {$x_z$};
  \draw[maparrow] (xu) -- node[above,lbl,sloped] {$\Tr_e$} (xv);
  \draw[maparrow] (xv) -- node[above,lbl,sloped] {$\Tr_f$} (xz);
  \draw[maparrow] (xz) -- node[below,lbl,sloped,pos=0.27] {$\Tr_g$} (xu);
\end{scope}
\begin{scope}[xshift=5.75cm]
  \foreach \k/\name in {0/exact,1/lax,2/oplax,3/a tube} {
    \begin{scope}[xshift=\k*2.55cm]
      \draw[fiber] (0,0.75) -- (0,3.1);
      \draw[fiber] (1.1,0.75) -- (1.1,3.1);
      \node[lbl,gray!50!black] at (0,3.35) {$\Fib_u$};
      \node[lbl,gray!50!black] at (1.1,3.35) {$\Fib_v$};
      \node[lbl] at (0.55,0.3) {\name};
      \node[dotv] (a\k) at (0,1.4) {};
      \node[lbl,left] at (a\k) {$x_u$};
    \end{scope}
  }
  \begin{scope}[xshift=0cm]
    \node[dotv] (b) at (1.1,1.95) {};
    \draw[maparrow] (a0) -- (b);
    \node[lbl,right] at (b) {$x_v$};
  \end{scope}
  \begin{scope}[xshift=2.55cm]
    \draw[line width=2.2pt,ink!55] (1.1,1.95) -- (1.1,3.1);
    \node[hollow] (b) at (1.1,1.95) {};
    \draw[maparrow] (a1) -- (b);
    \node[dotv] (c) at (1.1,2.6) {};
    \node[lbl,right] at (c) {$x_v$};
  \end{scope}
  \begin{scope}[xshift=5.1cm]
    \draw[line width=2.2pt,ink!55] (1.1,0.75) -- (1.1,1.95);
    \node[hollow] (b) at (1.1,1.95) {};
    \draw[maparrow] (a2) -- (b);
    \node[dotv] (c) at (1.1,1.25) {};
    \node[lbl,right] at (c) {$x_v$};
  \end{scope}
  \begin{scope}[xshift=7.65cm]
    \draw[line width=2.2pt,ink!55] (1.1,1.6) -- (1.1,2.7);
    \node[hollow] (b) at (1.1,1.6) {};
    \node[hollow] (bb) at (1.1,2.7) {};
    \draw[maparrow] (a3) -- (b);
    \draw[maparrow] (a3) -- (bb);
    \node[dotv] (c) at (1.1,2.15) {};
    \node[lbl,right] at (c) {$x_v$};
  \end{scope}
\end{scope}
\end{tikzpicture}

%% file: figures/miniatures.tex
\begin{tikzpicture}[x=1cm,y=1cm]
\newcommand{\minicell}[5]{%
  \node[#3,minimum width=4.5cm,minimum height=1.12cm,inner sep=2pt,align=center]
    at (#1,#2) {#4\\[1pt]{\footnotesize\color{black!65}#5}};}
\tikzset{open/.style={draw=black!25,rounded corners=3pt},
         binds/.style={fill=ink!10,rounded corners=3pt}}
\begin{scope}
  \node[vertex] (b) at (0,0) {$b$};
  \node[vertex] (v) at (2.2,0) {$v$};
  \draw[walk] (b) -- node[above=1pt,lbl] {$\Tr_w$} (v);
  \node[lbl] at (1.1,1.5) {\textbf{(a)} a walk};
\end{scope}
\begin{scope}[xshift=4.9cm]
  \node[vertex] (b) at (0,0) {$b$};
  \node[vertex] (v) at (2.2,0) {$v$};
  \draw[walk] (b) to[bend left=32] node[above=1pt,lbl] {$\Tr_w$} (v);
  \draw[walk] (b) to[bend right=32] node[below=1pt,lbl] {$\Tr_{w'}$} (v);
  \node[lbl] at (1.1,1.5) {\textbf{(b)} parallel walks};
\end{scope}
\begin{scope}[xshift=9.8cm]
  \node[vertex] (b) at (1.1,-0.5) {$b$};
  \draw[walk] (b) to[out=130,in=50,looseness=11,min distance=14mm]
    node[above=1pt,lbl] {$\Tr_c$} (b);
  \node[lbl] at (1.1,1.5) {\textbf{(c)} a closed walk};
\end{scope}
\node at (-1.55,-1.65) {$=$};
\node at (-1.55,-2.9) {$\le$};
\minicell{1.1}{-1.65}{open}{$x_v=\Tr_w(x_b)$}{sets $x_v$}
\minicell{6.0}{-1.65}{binds}{$\Tr_w(x_b)=\Tr_{w'}(x_b)$}{two maps agree}
\minicell{10.9}{-1.65}{binds}{$\Tr_c(x_b)=x_b$}{fixed point}
\minicell{1.1}{-2.9}{open}{$\Tr_w(x_b)\le x_v$}{bounds $x_v$}
\minicell{6.0}{-2.9}{open}{$\Tr_w(x_b)\vee\Tr_{w'}(x_b)\le x_v$}{bounds $x_v$}
\minicell{10.9}{-2.9}{binds}{$\Tr_c(x_b)\le x_b$}{pre-fixed point}
\end{tikzpicture}

%% file: sections/exact.tex
\section{Exact sections}\label{sec:exact}

Kirchhoff's voltage law is a statement about closed walks: on a circuit, the translations of
\cref{ex:translations} have a section exactly when every holonomy is the identity. Two features
of a circuit make this work. Its branches can be traversed in both directions, with opposite
drops, and translations are invertible. We now ask what remains when both are dropped.

\subsection{Sections through a point}

\begin{theorem}[Rooted sections]\label{thm:rooted}
Let $b$ be a vertex that reaches every vertex, and let $p\in \Fib_b$. The following are
equivalent.
\begin{enumerate}[label=\textup{(\roman*)}]
\item There is a section $x$ with $x_b=p$.
\item $\Tr_w(p)=\Tr_{w'}(p)$ whenever $w$ and $w'$ are walks from $b$ to the same vertex.
\end{enumerate}
The section is then unique: $x_v=\Tr_w(p)$ for any walk $w\colon b\walkto v$.
\end{theorem}

\begin{proof}
If $x$ is a section with $x_b=p$, then $\Tr_w(p)=x_v$ for every walk $w\colon b\walkto v$ by
\cref{obs:propagation}. This gives \textup{(ii)} and uniqueness. Conversely, assume
\textup{(ii)} and define $x_v=\Tr_w(p)$ for any walk $w\colon b\walkto v$; one exists, and the
choice does not matter. The empty walk gives $x_b=p$. The edges are the only constraints, and
each of them now compares two walks from $b$ to its target. For an edge $e\colon u\to v$ and a walk
$w\colon b\walkto u$, the walk $we$ ends at $v$, so $x_v=\Tr_{we}(p)=\Tr_e(\Tr_w(p))=\Tr_e(x_u)$.
\end{proof}

The theorem tells us that a section is determined by pairs of \emph{parallel} walks out of the
root. Closed walks are among them: comparing a closed walk at $b$ with the empty walk shows
that $p$ is fixed by every holonomy at $b$. But they are not all of them. Two parallel edges, the
simplest case of \cref{fig:miniatures}\textup{(b)}, form a graph with no nonempty closed walk,
and they do constrain $x_b$.

Closed walks do suffice when every vertex can return to the root without losing information.

\begin{proposition}[Injective returns]\label{prop:returns}
Let $b$ reach every vertex, and suppose that every vertex $v$ has a walk
$r_v\colon v\walkto b$ whose walk map is injective. Then $p\in \Fib_b$ is the value at $b$ of a
section if and only if $\Tr_c(p)=p$ for every closed walk $c$ at $b$, and that section is unique.
\end{proposition}

\begin{proof}
Necessity is \cref{obs:propagation}. For sufficiency, let $w,w'\colon b\walkto v$. Both $wr_v$
and $w'r_v$ are closed walks at $b$, so
$\Tr_{r_v}(\Tr_w(p))=p=\Tr_{r_v}(\Tr_{w'}(p))$, and injectivity of $\Tr_{r_v}$ gives
$\Tr_w(p)=\Tr_{w'}(p)$. Now apply \cref{thm:rooted}.
\end{proof}

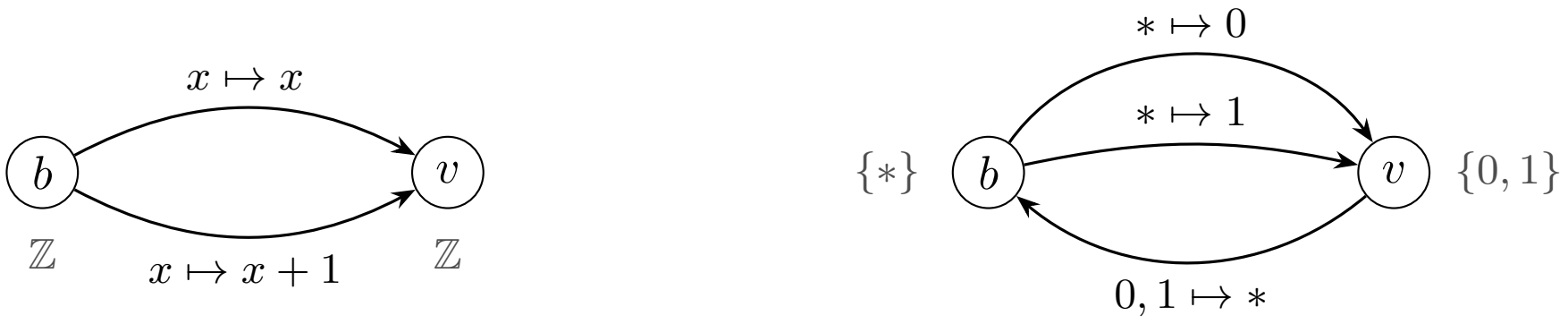
\begin{figure}[t]
\centering
\input{figures/failures}
\caption{The returns of \cref{prop:returns} must exist and be injective (\cref{ex:failures}).
Left: $v$ has no walk back to $b$. Right: the walk map of the return is not injective.}
\label{fig:failures}
\end{figure}

\begin{example}[Returns must exist and be injective]\label{ex:failures}
On the left of \cref{fig:failures}, two parallel edges from $b$ to $v$ carry the maps
$x\mapsto x$ and $x\mapsto x+1$ of $\Z$. The only closed walks are empty, so every holonomy is
the identity, but a section would need $x_v=x_b=x_b+1$. On the right, $\Fib_b=\{*\}$ and
$\Fib_v=\{0,1\}$; two edges from $b$ to $v$ send $*$ to $0$ and to $1$, and one edge returns
from $v$ to $b$. Every holonomy at $b$ fixes $*$, since $\Fib_b$ has one point, but a section
would need $x_v=0$ and $x_v=1$.
\end{example}

\subsection{Flat transports}

\begin{definition}[Flat transport]\label{def:flat}
A transport is \emph{flat} if every holonomy is the identity: $\Tr_c=\id$ for every closed walk
$c$, at every base.
\end{definition}

Flatness is the hypothesis of Kirchhoff's voltage law, and for gain graphs it is called
\emph{balance}. It says nothing about edges that lie on no closed walk. On the edges that do,
it makes the edge maps invertible (next theorem), so the injectivity that \cref{prop:returns}
had to assume follows.

\begin{theorem}[Flat transports are constant on components]\label{thm:flat}
A transport $\Tr$ is flat if and only if, for every vertex $b$ with strongly connected component
$C$, there are bijections $\varphi_v\colon \Fib_b\to \Fib_v$, one for each $v\in C$, such that
\begin{equation}\label{eq:trivialization}
  \Tr_e=\varphi_{\tgt(e)}\circ\varphi_{\src(e)}^{-1}
  \qquad\text{for every edge $e$ with both endpoints in $C$.}
\end{equation}
\end{theorem}

\begin{proof}
Let $\Tr$ be flat. For $v\in C$ choose walks $w_v\colon b\walkto v$ and $r_v\colon v\walkto b$.
Then $w_vr_v$ is a closed walk at $b$ and $r_vw_v$ is a closed walk at $v$, so
$\Tr_{r_v}\circ \Tr_{w_v}=\id$ and $\Tr_{w_v}\circ \Tr_{r_v}=\id$. Hence
$\varphi_v=\Tr_{w_v}$ is a bijection with inverse $\Tr_{r_v}$. For an edge $e\colon u\to v$ with
$u,v\in C$, the walk $w_u\,e\,r_v$ is closed at $b$, so
$\Tr_{r_v}\circ \Tr_e\circ \Tr_{w_u}=\id$, which is \eqref{eq:trivialization}.

Conversely, a closed walk $c=e_1\cdots e_k$ at $b$ visits only vertices of $C$, because each of
them is reached from $b$ and reaches $b$ along $c$. Writing $v_0,\dots,v_k$ for the vertices it
visits, with $v_0=v_k=b$, the composite
$\Tr_c=(\varphi_{v_k}\varphi_{v_{k-1}}^{-1})\cdots(\varphi_{v_1}\varphi_{v_0}^{-1})$ telescopes
to $\varphi_{v_k}\varphi_{v_0}^{-1}=\id$.
\end{proof}

The theorem tells us that inside a strongly connected component a flat transport is a constant
transport in disguise: after identifying each fiber with $\Fib_b$ through $\varphi_v$, every
edge map becomes the identity. Edges between different components are not constrained at all.
On a strongly connected graph parallel walks then have equal walk maps, and \cref{thm:rooted}
gives the following.

\begin{corollary}[Sections of a flat transport]\label{cor:flat-sections}
If $G$ is strongly connected and $\Tr$ is flat, then for every vertex $b$ the map $x\mapsto x_b$
is a bijection from the sections of $\Tr$ to $\Fib_b$.
\end{corollary}

\subsection{Balance is switching, without inverses}

For the gain transports of \cref{ex:gains}, \cref{thm:flat} is the classical equivalence of
balance and switching, with one difference: inverses are a conclusion and not a hypothesis.
Write $\units{M}$ for the group of invertible elements of a monoid $M$. To \emph{switch} a
labeling by a function $\eta\colon V\to\units{M}$ is to replace every label $g_e$ by
$\eta_{\tgt(e)}^{-1}\,g_e\,\eta_{\src(e)}$, a change of coordinates at every vertex. Condition
\textup{(ii)} below says that some switching makes every label $1$.

\begin{corollary}[Balance is switching]\label{cor:switching}
Let $M$ be a monoid and $g\colon E\to M$ a labeling of a graph in which every edge lies on a
closed walk. The following are equivalent.
\begin{enumerate}[label=\textup{(\roman*)}]
\item $g_c=1$ for every closed walk $c$.
\item There is a function $\eta\colon V\to \units{M}$ with
  $g_e=\eta_{\tgt(e)}\,\eta_{\src(e)}^{-1}$ for every edge $e$.
\end{enumerate}
\end{corollary}

\begin{proof}
Condition \textup{(i)} says that the regular transport of $g$ is flat. Choose a base $b$ in each
strongly connected component and take $w_v$, $r_v$ and $\varphi_v$ as in the proof of
\cref{thm:flat}. Here $\varphi_v$ is left multiplication by $g_{w_v}$, with inverse left
multiplication by $g_{r_v}$, so $\eta_v=g_{w_v}$ is invertible. An edge on a closed walk has
both endpoints in one component, and evaluating \eqref{eq:trivialization} at $1\in M$ gives
\textup{(ii)}. Conversely, \textup{(ii)} makes the label of every closed walk telescope to $1$.
\end{proof}

In a gain graph in the sense of Zaslavsky the labels lie in a group and every edge can be
traversed backwards with the inverse label. In our terms the graph contains a reverse edge
$\bar e$ for every edge $e$, with $g_{\bar e}=g_e^{-1}$, so every edge lies on the closed walk
$e\bar e$ and the hypothesis of \cref{cor:switching} holds. The corollary is then the theorem
that a gain graph is balanced exactly when it can be switched to the identity
labeling~\cite{Zaslavsky1989}. Balance is defined there by the \emph{circles} of the graph, the cycles
that are not a backtrack $e\bar e$, and not by all closed walks. It is the same condition: if every circle has label $1$, a closed walk
that is not a circle contains a circle or a backtrack $e\bar e$, and removing it does not
change the label. For $M=\{+1,-1\}$ it is Harary's theorem~\cite{Harary1953}: a
signed graph is balanced exactly when its vertices split into two classes, $\eta=+1$ and
$\eta=-1$, so that the negative edges are exactly those running between the classes. For
$M=(\R,+)$ it is Kirchhoff's voltage law, and $\eta$ is the potential.

\begin{remark}[Fixed points are weaker than flatness]\label{rem:unique-games}
A section needs less than flatness. Suppose every edge map is a bijection and every edge can
be traversed backwards along the inverse map, as in a constraint system in which each
constraint is a bijection between the values of two variables~\cite{Khot2002}. Every walk map
is then injective, so by \cref{prop:returns} the sections on a strongly connected graph correspond to
the points of $\Fib_b$ fixed by all holonomies at $b$. A single loop labeled by the
transposition of $1$ and $2$ on $\{1,2,3\}$ is not flat, yet it has the section $3$.
\end{remark}

%% file: figures/failures.tex
\begin{tikzpicture}[x=1cm,y=1cm]
\begin{scope}
  \node[vertex] (b) at (0,0) {$b$};
  \node[vertex] (v) at (3,0) {$v$};
  \draw[edge] (b) to[bend left=28] node[above,lbl] {$x\mapsto x$} (v);
  \draw[edge] (b) to[bend right=28] node[below,lbl] {$x\mapsto x+1$} (v);
  \node[lbl,gray!60!black] at (0,-0.6) {$\Z$};
  \node[lbl,gray!60!black] at (3,-0.6) {$\Z$};
\end{scope}
\begin{scope}[xshift=7cm]
  \node[vertex] (b) at (0,0) {$b$};
  \node[vertex] (v) at (3,0) {$v$};
  \draw[edge] (b) to[bend left=55] node[above,lbl] {$*\mapsto 0$} (v);
  \draw[edge] (b) to[bend left=12] node[above,lbl] {$*\mapsto 1$} (v);
  \draw[edge] (v) to[bend left=40] node[below,lbl] {$0,1\mapsto *$} (b);
  \node[lbl,gray!60!black] at (-0.75,0) {$\{*\}$};
  \node[lbl,gray!60!black] at (3.85,0) {$\{0,1\}$};
\end{scope}
\end{tikzpicture}

%% file: sections/lax.tex
\section{Lax sections}\label{sec:lax}

A lax section satisfies $\Tr_e(x_{\src(e)})\le x_{\tgt(e)}$ on every edge. For translations
these are difference constraints, for affine maps they are linear inequalities in two
variables, and for programs they are inductive invariants.

When the fibers are complete lattices, the family that is the top element everywhere is a lax
section, so existence is not in question. Two other questions are. Given a family $\low$ of
lower bounds, what is the least lax section above it? And which values can a lax section take
at a given vertex?

\subsection{The least lax section}

For a family $\low$, called the \emph{lower data}, define the \emph{Bellman operator} on
families by
\begin{equation}\label{eq:bellman}
  \Bell_\low(x)_v \;=\; \low_v \;\vee \bigvee_{e\,:\,\tgt(e)=v} \Tr_e\bigl(x_{\src(e)}\bigr).
\end{equation}
It joins the lower bound at $v$ with everything that arrives at $v$ along one edge.

\begin{theorem}[Least lax section]\label{thm:least}
Let $\Tr$ be a monotone transport whose fibers are complete lattices, and let $\low$ be a
family.
\begin{enumerate}[label=\textup{(\alph*)}]
\item The pointwise meet of any set of lax sections is a lax section. Hence there is a least
  lax section above $\low$; we denote it $\least{\low}$.
\item A family $x$ is a lax section above $\low$ if and only if $\Bell_\low(x)\le x$, and
  $\least{\low}$ is the least fixed point of~$\Bell_\low$.
\item If every edge map preserves nonempty joins, then
  \[
    \least{\low}_v \;=\; \bigvee_{w\,:\,u\walkto v} \Tr_w(\low_u),
  \]
  the join over all walks that end at $v$, from any vertex $u$, the empty walk included.
\end{enumerate}
\end{theorem}

\begin{proof}
\textup{(a)} Let $x$ be the meet of lax sections $x^i$. For every edge $e\colon u\to v$ and
every $i$ we have $\Tr_e(x_u)\le \Tr_e(x^i_u)\le x^i_v$ by monotonicity, so $\Tr_e(x_u)\le x_v$.
The meet of all lax sections above $\low$ is therefore the least of them.

\textup{(b)} By the definition of a join, $\Bell_\low(x)\le x$ says that $\low\le x$ and that
$\Tr_e(x_{\src(e)})\le x_{\tgt(e)}$ for every $e$. The operator $\Bell_\low$ is monotone, and the
least pre-fixed point of a monotone operator on a complete lattice is its least fixed
point~\cite{Tarski1955}.

\textup{(c)} Let $y_v$ denote the join on the right. The empty walk at $v$ gives $\low\le y$,
and it makes the join nonempty. For an edge $e\colon v\to z$, preservation of nonempty joins
gives
$\Tr_e(y_v)=\bigvee_w \Tr_{we}(\low_u)\le y_z$, so $y$ is a lax section. If $x$ is any lax
section above $\low$, then $\Tr_w(\low_u)\le \Tr_w(x_u)\le x_v$ by \cref{obs:propagation},
so $y\le x$.
\end{proof}

Parts \textup{(b)} and \textup{(c)} are classical theorems in the examples. For translations of
$[-\infty,\infty]$ with $\low$ equal to $0$ at one vertex and $-\infty$ elsewhere, part
\textup{(c)} says that $\least{\low}_v$ is the supremum of the weights of the walks from that
vertex to $v$. After a change of sign these are shortest-path distances, and iterating $\Bell_\low$ from
$\low$ is the Bellman--Ford algorithm~\cite{Bellman1958}; the join over walks is the
\emph{algebraic path problem}~\cite{Carre1971,Tarjan1981}. For programs, part \textup{(b)} is
the least inductive invariant~\cite{CousotCousot1977}, and part \textup{(c)} is the fact that
it agrees with the join over all executions when the statements distribute over
joins~\cite{Kildall1973,KamUllman1977}.

Since $\least{\low}$ is the least lax section above $\low$, a lax section between a lower
bound $\low$ and an upper bound $\upp$ exists if and only if $\least{\low}\le \upp$.

\subsection{Lax sections through a point}

In the lax regime parallel walks force nothing at $b$ (\cref{fig:miniatures}): $x_v$ only has
to dominate both images of $x_b$, and their join does. This is why the lax counterpart of \cref{prop:returns} needs no returns and no
injectivity.

\begin{theorem}[Lax sections through a point]\label{thm:synchronized}
Let $\Tr$ be a transport whose fibers are complete lattices and whose edge maps preserve
arbitrary joins. Let $b$ be a vertex and $p\in \Fib_b$. There is a lax section $x$ with
$x_b=p$ if and only if
\[
  \Tr_c(p)\le p\qquad\text{for every closed walk $c$ at $b$.}
\]
The least such section is $x_v=\bigvee_{w\colon b\walkto v}\Tr_w(p)$.
\end{theorem}

\begin{proof}
Necessity is \cref{obs:propagation}. For sufficiency let $\low$ be $p$ at $b$ and the bottom
element elsewhere, and let $x=\least{\low}$. A map that preserves arbitrary joins preserves
the empty join, so walk maps send bottom to bottom, and \cref{thm:least}\textup{(c)} reduces
to $x_v=\bigvee_{w\colon b\walkto v}\Tr_w(p)$. At $v=b$ the walks are the closed walks at $b$.
Each contributes $\Tr_c(p)\le p$, and the empty one contributes $p$, so $x_b=p$. Every lax
section with value $p$ at $b$ lies above $\low$, hence above $x$.
\end{proof}

The test asks for a \emph{common} pre-fixed point: one point $p$ must work for every holonomy
at $b$. \Cref{sec:closedwalks} shows when it is enough to test closed walks one at a time, each
for a pre-fixed point of its own.

\begin{remark}[The empty join]\label{rem:bottom}
\Cref{thm:least}\textup{(c)} asks for nonempty joins only, because the walks that end at a
vertex include its empty walk. \Cref{thm:synchronized} uses the empty join as well, and cannot do
without it. Take one edge $e\colon u\to b$, let both fibers be the chain $\{0<1\}$, and let
$\Tr_e$ be the constant map $1$, which preserves nonempty joins but not the bottom element.
The only closed walk at $b$ is empty, so $p=0$ passes the test, and yet every lax section has
$x_b\ge \Tr_e(x_u)=1$. Preserving the bottom element is what keeps the vertices that $b$ does
not reach from imposing a bound at $b$.
\end{remark}

%% file: sections/closedwalks.tex
\section{Testing closed walks one at a time}\label{sec:closedwalks}

\Cref{obs:propagation} gives a necessary condition: the value at a vertex $b$ of a section is a
fixed point of every holonomy at $b$, and for a monotone transport the value of a lax or oplax
section is a pre-fixed or post-fixed point. There are two ways to turn these conditions into a
test. The \emph{synchronized} test asks for one point that works for all closed walks at $b$;
\cref{prop:returns,thm:synchronized} say when it is sufficient. The \emph{cyclewise} test
examines closed walks one at a time and asks only that each holonomy have a fixed or pre-fixed
point of its own. The classical criteria are cyclewise. We show that they owe this to holonomies
that fix, or pre-fix, every point or none, as translations do, and exhibit the failure of the
cyclewise test for the next simplest maps. For monotone maps on totally ordered fibers and
finitely many edges, we then say what determines existence in place of the cyclewise test: the
cycles at each vertex, tested jointly, and the paths between vertices.

\subsection{Translations: each closed walk can be tested alone}\label{sec:translations}

Constraints can also be mixed: each edge $e\colon u\to v$ may impose any of the three conditions
of \cref{fig:transport}, $\Tr_e(x_u)\le x_v$, $\Tr_e(x_u)=x_v$ or $x_v\le\Tr_e(x_u)$, as when
a schedule bounds the delay between two events from below and from above,
$\alpha\le x_v-x_u\le\beta$. A family that meets every condition is a \emph{mixed section}.
Recall that a \emph{lower adjoint} of a monotone map $f\colon P\to Q$ is a monotone map
$\ladj{f}\colon Q\to P$ with $\ladj{f}(y)\le x$ exactly when $y\le f(x)$; the lower adjoint of
$x\mapsto x+d$ is $y\mapsto y-d$. If $\Tr_e$ has one, the upper condition $x_v\le\Tr_e(x_u)$ is
the lower condition $\ladj{\Tr_e}(x_v)\le x_u$ on the reversed edge, and an equation imposes
both. Let $\ladj{G}$ have an edge $e\colon u\to v$ carrying $\Tr_e$ for each lower or equality
condition, and an edge $\bar e\colon v\to u$ carrying $\ladj{\Tr_e}$ for each upper or equality
condition. When every map of an upper or equality condition has a lower adjoint, the mixed
sections are the lax sections on $\ladj{G}$, and the results on lax sections apply to them: on complete lattices, for instance, \cref{thm:least} gives the least
mixed section above $\low$ when the maps of the lower conditions are monotone.

\begin{theorem}[Cycle criterion]\label{thm:translations}
Let $A$ be a linearly ordered abelian group, and let $G$ have finitely many edges, each edge
$e\colon u\to v$ imposing one of $x_v-x_u\ge d_e$, $x_v-x_u=d_e$ and $x_v-x_u\le d_e$, with
$d_e\in A$. Give the edges $e$ of $\ladj{G}$ the weights $d_e$ and its reversed edges $\bar e$
the weights $-d_e$. The constraints have a solution if and only if no closed walk of $\ladj{G}$
has positive weight.
\end{theorem}

\begin{proof}
By the reversal above we may assume that every edge is lax and $\ladj{G}=G$; the condition
on an edge $e\colon u\to v$ is then $x_u+d_e\le x_v$. If $x$ satisfies it, then
$x_b+\wt(c)\le x_b$ for a closed walk $c$ at $b$ by \cref{obs:propagation}, so $\wt(c)\le 0$.

Conversely, suppose no closed walk has positive weight. A walk that uses an edge twice contains
a nonempty closed walk, and deleting it does not lower the weight. So among the walks ending at
$v$, the weight is maximized by one that repeats no edge, and there are finitely many of those.
Let $x_v$ be this maximum. If $e\colon u\to v$ and $w$ is a walk of weight $x_u$ ending at $u$,
then $we$ ends at $v$, so $x_u+d_e\le x_v$.
\end{proof}

The solution built in the proof is the least one with nonnegative values, and it is the join over walks of \cref{thm:least}\textup{(c)} in a setting where the group need not be complete.
Three classical theorems are special cases.
\begin{itemize}
\item \emph{All edges lax.} For $A=\R$ this is \cref{thm:classical}, the criterion behind the
  Bellman--Ford algorithm~\cite{Bellman1958}, and Farkas' lemma for the
  incidence matrix of the graph: potentials are dual to circulations, and every nonnegative
  circulation is a nonnegative combination of closed walks~\cite{FordFulkerson1962}.
\item \emph{All edges exact.} Now $\ladj{G}$ contains every edge in both directions, with
  opposite weights. A closed walk and its reverse have opposite weights, so the condition says
  that every closed walk of $\ladj{G}$ has weight zero: Kirchhoff's voltage law.
\item \emph{Mixed.} A simple temporal problem, a system of constraints $\alpha\le x_v-x_u\le\beta$,
  is consistent exactly when its \emph{distance graph}, in which an edge from $u$ to $v$ of
  weight $a$ stands for $x_v-x_u\le a$, has no negative
  cycle~\cite[Theorem~3.1]{DechterMeiriPearl1991}; the distance graph is $\ladj{G}$ with every
  edge reversed and its weight negated.
\end{itemize}

Why is it enough here to test closed walks one at a time? A translation of a linearly ordered
group has either every point as a pre-fixed point, when its weight is at most zero, or none. So
as soon as each holonomy has a pre-fixed point, all holonomies share all points, and the
requirement of a common point, which is the content of \cref{thm:synchronized}, costs nothing.
The finiteness of the edge set then stands in for the completeness assumed there.

\subsection{Two loops: every closed walk passes and there is no solution}

\begin{figure}[t]
\centering
\input{figures/twoloops}
\caption{The cyclewise test is not sufficient for affine maps. Each loop has pre-fixed points,
drawn as thick half-lines, and no point is pre-fixed by both.}
\label{fig:two-loops}
\end{figure}
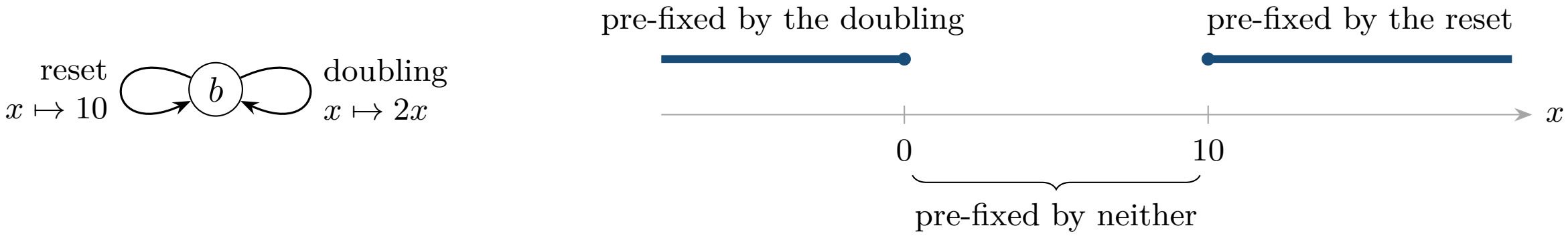

\begin{example}[Two loops]\label{ex:two-loops}
Take one vertex with fiber $\R$ and two loops, a \emph{reset} $\rho(x)=10$ and a
\emph{doubling} $\delta(x)=2x$; both are affine with nonnegative slope, as in \cref{ex:affine}. A lax section is a
real number $x$ with
\[
  10\le x\qquad\text{and}\qquad 2x\le x ,
\]
and there is none. Yet every holonomy has a pre-fixed point. A closed walk is a word in $\rho$
and $\delta$. If it never resets, its holonomy is $x\mapsto 2^kx$, where $k$ counts the doublings, and every $x\le 0$ is a pre-fixed
point. If it resets, its holonomy is the constant $10\cdot 2^j$, where $j$ counts the doublings
after the last reset, and every $x\ge 10\cdot 2^j$ is a pre-fixed point. Each closed walk passes
its own test, and the tests of the two loops have no point in common (\cref{fig:two-loops}).
\end{example}

The graph is finite and the maps are monotone and affine. Nor does the obstruction come from
the reset forgetting its input. The loops $x\mapsto 2x$ and $x\mapsto x/3+1$ are bijections of the real line, and a lax section
would need $x\le 0$ and $x\ge 3/2$. Yet a composite of $k$ copies of the first and $j$ of the
second, in any order, has slope $2^k3^{-j}$, which is $1$ only for the empty composite. So
every holonomy has a fixed point, and not merely a pre-fixed one.

The obstruction has been met before. For linear inequalities with two variables per inequality, Shostak exhibits an
unsatisfiable system whose graph has no infeasible cycle, and recovers a cycle test only after
adding, for every cycle, the bound on a single variable that results from composing the
inequalities around it, the \emph{residue} of the cycle~\cite[\S~3]{Shostak1981}. The
certificates of infeasibility of Cohen and Megiddo consist of a walk together with a closed
walk~\cite[\S~2.5]{CohenMegiddo1994}, as here: the reset supplies a bound and the
doubling amplifies it without limit. In the dual theory of flows with gains this shape has a
name: a \emph{bicycle} is a cycle that generates flow, joined by a path to a cycle that absorbs
it, and bicycles take their place beside the cycles of ordinary flows as the elementary
circulations~\cite{Wayne2002}. In that vocabulary Dadush et al.\ state Shostak's theorem: a
monotone system with two variables per inequality is infeasible exactly when its graph contains
a negative unit-gain cycle or a negative bicycle~\cite[Theorem~3.3]{DadushKNV2021}.
For relations in place of functions the analogue is
Montanari's observation that a network of constraints can be path-consistent and
unsatisfiable~\cite{Montanari1974}: coloring the complete graph on four vertices with three
colors is an instance.

\subsection{Chains: residues and paths determine existence}

The residues of Shostak recalled after \cref{ex:two-loops} carry over to all monotone maps on
chains. The \emph{residue} at a vertex $v$ is the set $R_v\subseteq\Fib_v$ of points that are
pre-fixed by the holonomy of every cycle at $v$. An \emph{interval} of a chain is a subset that
contains every point between two of its points.

\begin{theorem}[Residues and paths]\label{thm:residues}
Let $\Tr$ be a monotone transport whose fibers are chains, on a graph with finitely many edges.
It has a lax section if and only if there are intervals $I_v\subseteq R_v$ such that for every
path $w\colon u\walkto v$ there are $y\in I_u$ and $y'\in I_v$ with $\Tr_w(y)\le y'$. If every fiber is the same linearly ordered field and the edge
maps are convex, then every $R_v$ is an interval, and the condition is that for every path
$w\colon u\walkto v$ there are $y\in R_u$ and $y'\in R_v$ with $\Tr_w(y)\le y'$.
\end{theorem}

\begin{proof}
If $x$ is a lax section, then $\Tr_w(x_u)\le x_v$ for every walk $w\colon u\walkto v$ by
\cref{obs:propagation}, so $x_v\in R_v$, and the intervals $I_v=\{x_v\}$ pass every test with
$y=x_u$ and $y'=x_v$. Conversely, let the intervals $I_v$ pass the tests. Only finitely many
paths start or end at a given vertex, since a path uses no edge twice. Choose witnesses $y_w\in I_u$ and $y'_w\in I_v$ for each path
$w\colon u\walkto v$, let $q_u$ be the least $y_w$ over the paths $w$ that start at $u$, and let
$x_v$ be the largest $\Tr_w(q_u)$ over the paths $w\colon u\walkto v$. The empty path at $v$
gives $q_v\le x_v$, and if $w\colon u\walkto v$ attains the maximum, then
$x_v=\Tr_w(q_u)\le\Tr_w(y_w)\le y'_w$. Both bounds lie in $I_v$, and therefore so does $x_v$.
Now let $e\colon v\to v'$ be an edge and let $w\colon u\walkto v$ attain $x_v$. If $w$ followed by
$e$ is a path, then $\Tr_e(x_v)\le x_{v'}$ by the choice of $x_{v'}$. Otherwise it returns to
$v'$, and it splits into a path $w'\colon u\walkto v'$ followed by a cycle $c$ at $v'$, so
that
$\Tr_e(x_v)=\Tr_c(\Tr_{w'}(q_u))\le\Tr_c(x_{v'})\le x_{v'}$ because
$x_{v'}\in I_{v'}\subseteq R_{v'}$.

For convex edge maps every holonomy is convex and nondecreasing, so its pre-fixed points form an
interval, and so does their intersection $R_v$, which is then a choice of $I_v$; enlarging each
$I_v$ to $R_v$ keeps every test passed.
\end{proof}

Enlarging an interval only makes the tests easier to pass, so the intervals may be taken maximal:
the condition asks for one maximal interval of each residue, not for a point of it.

In \cref{ex:two-loops} the two loops are the only cycles, and the residue is empty. The
intervals cannot be replaced by the residues. On $\R$, let edges $u\to v$ and $v\to z$ carry
$t\mapsto t+5$ and $t\mapsto t$, and put the loops $t\mapsto 0$ at $u$,
$t\mapsto\max(t,\min(2t,10))$ at $v$ and $t\mapsto 2t-7$ at $z$. The residues are $[0,\infty)$,
$(-\infty,0]\cup[10,\infty)$ and $(-\infty,7]$, and every path passes its test against them;
the path from $u$ to $z$, for one, carries $0$ to $5\le 7$. Yet a lax section would have
$x_v\ge x_u+5\ge 5$, hence $x_v\ge 10$, and $7\ge x_z\ge x_v$. In terms of maximal intervals, the
residue at $v$ has two, and each fails a test: $(-\infty,0]$ fails the edge from $u$, which
carries every point of $[0,\infty)$ to at least $5$, and $[10,\infty)$ fails the edge to $z$.

%% file: figures/twoloops.tex
\begin{tikzpicture}[x=1cm,y=1cm]
\begin{scope}
  \node[vertex] (b) at (0,0.25) {$b$};
  \draw[edge] (b) to[loop left,min distance=10mm,out=155,in=205,looseness=8]
    node[left,lbl,align=right] {reset\\$x\mapsto 10$} (b);
  \draw[edge] (b) to[loop right,min distance=10mm,out=25,in=-25,looseness=8]
    node[right,lbl,align=left] {doubling\\$x\mapsto 2x$} (b);
\end{scope}
\begin{scope}[xshift=4.8cm]
  \draw[-{Stealth[length=5pt]},gray!70] (-0.4,0) -- (8.2,0) node[right,lbl] {$x$};
  \foreach \x/\l in {2/0,5/10} {
    \draw[gray!70] (\x,-0.09) -- (\x,0.09);
    \node[lbl,below] at (\x,-0.12) {$\l$};
  }
  \draw[line width=2.2pt,ink] (-0.4,0.55) -- (2,0.55);
  \node[dotv,ink] at (2,0.55) {};
  \node[lbl,above] at (0.8,0.65) {pre-fixed by the doubling};
  \draw[line width=2.2pt,ink] (5,0.55) -- (8.0,0.55);
  \node[dotv,ink] at (5,0.55) {};
  \node[lbl,above] at (6.5,0.65) {pre-fixed by the reset};
  \draw[decorate,decoration={brace,amplitude=4pt,mirror}] (2.08,-0.6) -- (4.92,-0.6)
    node[midway,below=4pt,lbl] {pre-fixed by neither};
\end{scope}
\end{tikzpicture}

%% file: sections/generation.tex
\section{Holonomy generation}\label{sec:generation}

Closed walks are tests in \cref{sec:exact,sec:lax,sec:closedwalks}: a closed walk that fails rules a solution out.
Here they play the opposite role. They no longer determine existence, but they generate the solutions, for all monotone maps, provided the fibers are totally
ordered. Let $\Tr$ be monotone and let every fiber be a chain, such as $\R$, $[0,\infty]$, $[0,1]$ or a finite chain, and let $G$ have
finitely many edges. Given lower data $\low$, the \emph{max-equations} ask that
\[
  x_v=\max\Bigl(\{\low_v\}\cup\bigl\{\Tr_e(x_{\src(e)}) : \tgt(e)=v\bigr\}\Bigr)
\]
at every vertex $v$. The maximum is taken over a finite nonempty set, so it exists in every
chain and is one of the listed values: the max-equations say that $x$ is a lax section above
$\low$ in which every value is attained, by its lower bound or along an incoming edge. We
write $\Bell_\low(x)_v$ for the right-hand side. When the fibers are complete this is the
Bellman operator~\eqref{eq:bellman}, so the solutions are its fixed points, and the least of
them is $\least{\low}$. The condition is local, however, and a solution need not be the least one
(\cref{ex:latch}). The max-equations are the equilibrium equations of a network in which each
node takes the strongest of its inputs, and in the translation case they are the equations of
max-plus algebra.

\begin{definition}[Tight edges and the seed]\label{def:tight}
An edge $e\colon u\to v$ is \emph{tight} at a family $x$ if $\Tr_e(x_u)=x_v$. A \emph{tight
closed walk} is a nonempty closed walk all of whose edges are tight. We write $S(x)$ for the set
of bases of tight closed walks. Given lower data $\low$, the \emph{seed} of $x$ is the family
$\sigma$ with $\sigma_v=x_v$ for $v\in S(x)$ and $\sigma_v=\low_v$ at every other vertex.
\end{definition}

\begin{theorem}[Holonomy generation]\label{thm:generation}
Let $\Tr$ be a monotone transport whose fibers are chains, on a graph with finitely many edges,
and let $x$ solve the max-equations for $\low$, with seed $\sigma$.
\begin{enumerate}[label=\textup{(\alph*)}]
\item For every $b\in S(x)$, the value $x_b$ is a fixed point of the holonomy of a nonempty
  closed walk at $b$.
\item For every vertex $v$, the value $x_v$ is the greatest of the values $\Tr_w(\sigma_u)$
  over the paths $w\colon u\walkto v$.
\item $x$ is the least lax section above $\sigma$.
\item Started at $\sigma$, the iteration $y\mapsto\Bell_\sigma(y)$ reaches $x$ in $|E|$ rounds, and in
  $|V|-1$ rounds when $V$ is finite and nonempty.
\end{enumerate}
\end{theorem}

\begin{figure}[t]
\centering
\input{figures/lasso}
\caption{Tracing tight edges backwards from $v$. The trace either stops at a vertex whose
value is its lower bound (left) or closes into a tight closed walk (right). Either way $x_v$
is carried along tight edges from a value of the seed $\sigma$.}
\label{fig:lasso}
\end{figure}
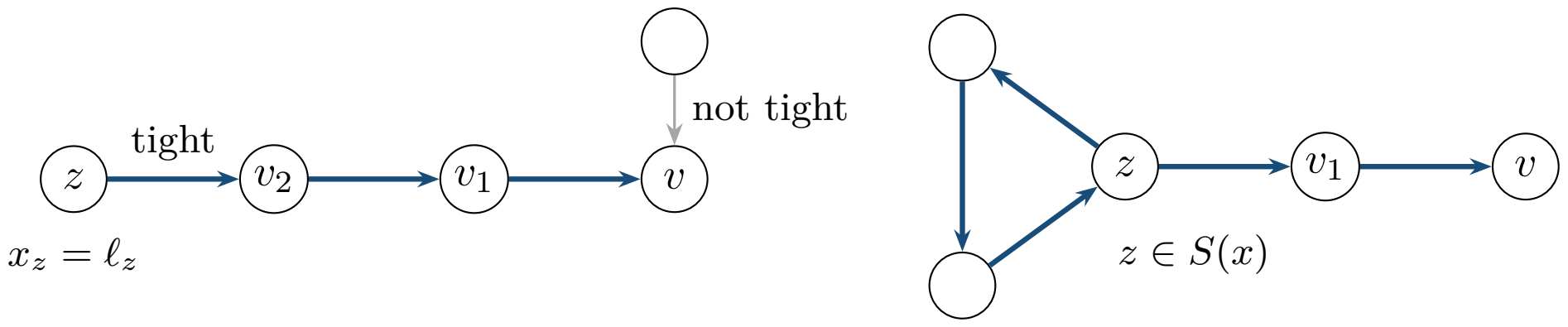

\begin{proof}
\textup{(a)} A tight closed walk $c$ at $b$ has $\Tr_c(x_b)=x_b$ by
\cref{obs:propagation}\textup{(a)}.

\textup{(b)} Since $\sigma\le x$ and $x$ is a lax section, every walk $w\colon u\walkto v$ has
$\Tr_w(\sigma_u)\le \Tr_w(x_u)\le x_v$, by monotonicity and \cref{obs:propagation}\textup{(b)}.
It remains to find a path for which equality holds. Fix $v$ and trace
tight edges backwards (\cref{fig:lasso}). If $x_v\ne\low_v$, then $x_v$ is attained by an
incoming edge $e_1\colon v_1\to v$, which is therefore tight. If $x_{v_1}\ne\low_{v_1}$, there
is a tight edge $e_2\colon v_2\to v_1$, and so on. Stop when the trace reaches a vertex $z$ with
$x_z=\low_z$, or returns to a vertex $z$ that it has already visited. Until then the traced
edges have distinct targets, so one of the two happens within $|E|$ steps. In the second case
the edges traced between the two visits of $z$ form a tight closed walk at $z$, so
$z\in S(x)$. In both cases $x_z=\sigma_z$, and the edges traced from the first visit of $z$ down
to $v$ form a path $w\colon z\walkto v$ of tight edges, as the trace stops at its first repeat. By \cref{obs:propagation}\textup{(a)},
$x_v=\Tr_w(x_z)=\Tr_w(\sigma_z)$.

\textup{(c)} We have seen that $x$ is a lax section above $\sigma$. If $y$ is another, then
$\Tr_w(\sigma_u)\le \Tr_w(y_u)\le y_v$ for every walk $w\colon u\walkto v$, so $x_v\le y_v$
by~\textup{(b)}.

\textup{(d)} A monotone map of a chain preserves binary joins, so $k$ rounds of the iteration
give at $v$ the greatest $\Tr_w(\sigma_u)$ over the walks $w\colon u\walkto v$ with at most $k$
edges. These values are at most $x_v$, as in~\textup{(b)}, and include the values along paths,
since a path has at most $|E|$ edges, and at most $|V|-1$ when $V$ is finite and nonempty;
by~\textup{(b)} their greatest is $x_v$.
\end{proof}

The theorem tells us that a solution of the max-equations is determined by the lower data and
by its values on its tight closed walks, that those values are fixed points of holonomies, and
how the solution is recovered from them. Part~\textup{(d)} involves no continuity. On $[0,\infty]$ with $\low=0$, take one
vertex and the loop that sends $t<1$ to $(t+1)/2$ and $t\ge 1$ to $2$. The iterates of
$\Bell_\low$ from $\low$ increase to $1$, which is not a solution; the only solution is $2$,
a fixed point of the loop and hence its own seed, which no finite iterate from $\low$ reaches.

The theorem recovers a solution from data read off that solution, the set $S(x)$ and the
values on it. It does not say which fixed points of holonomies arise in this way: on $[0,1]$
with $\low=0$, one vertex with an identity loop and a loop of constant value $1$ has the single
solution $1$, though the identity loop fixes every point. Nor does it determine whether solutions
exist: on complete chains the least lax section is one, and on $\R$ a single loop
$t\mapsto t+1$ leaves none, since no $x$ has $x+1\le x$. What the theorem adds to reconstruction is a comparison. By
part~\textup{(c)}, a solution $x$ lies below a lax section $y$ above $\low$ as soon as
$x_z\le y_z$ for every $z\in S(x)$, and \cref{cor:uniqueness} uses it in this form.

Of the hypotheses one might expect, completeness is absent: the least lax section above $\sigma$
exists because $x$ is one. Finiteness of $E$ and the total order cannot be dropped. Without
finitely many edges: on
an infinite path $\cdots\to v_2\to v_1\to v_0$ with identity maps on $[0,1]$ and $\low=0$, the
constant family $1$ is a solution, and there is no closed walk to hold it up. Without the total
order: take one vertex whose fiber is the lattice of subsets of $\{1,2\}$, with
$\low=\emptyset$ and the two loops $X\mapsto X\cap\{1\}$ and $X\mapsto X\cap\{2\}$. Both
preserve all joins, and every $X$ is a fixed point of $\Bell_\low$, but at $X=\{1,2\}$ neither
loop is tight. What a chain contributes is exactly this: a finite join is attained by one of
its terms. Parts \textup{(a)}--\textup{(c)} use nothing else of the order, and they hold for
partially ordered fibers when a solution is taken to be a lax section above $\low$ in which
every value is its lower bound or is attained along an incoming edge; part \textup{(d)} needs
the maxima that define $\Bell_\sigma$.

\begin{corollary}[Uniqueness]\label{cor:uniqueness}
Let $\Tr$ be a monotone transport whose fibers are complete chains, on a graph with finitely
many edges, and suppose that the holonomy of every cycle has exactly one fixed point. Then the
max-equations have exactly one solution, the least lax section $\least{\low}$.
\end{corollary}

\begin{proof}
The least lax section is a solution by \cref{thm:least}\textup{(b)}. Let $x$ be any solution.
Then $\least{\low}\le x$, because $x$ is a lax section above $\low$. For $b\in S(x)$, a tight
closed walk $c$ at $b$ contains a tight cycle $c'$, based at some vertex $z$, so $x_z$ is a
fixed point of $\Tr_{c'}$, hence its only fixed point and so its least one. The least fixed
point of a monotone map of a complete lattice lies below every pre-fixed
point~\cite{Tarski1955}, and $\least{\low}_z$ is a pre-fixed point of $\Tr_{c'}$ by
\cref{obs:propagation}\textup{(b)}, so $x_z\le\least{\low}_z$. The part $w$ of $c$ from $z$ to
$b$ consists of tight edges, so $x_b=\Tr_w(x_z)\le \Tr_w(\least{\low}_z)\le\least{\low}_b$.
Thus $\least{\low}$ is a lax section above the seed of $x$, and $x\le\least{\low}$ by
\cref{thm:generation}\textup{(c)}.
\end{proof}

By the same theorem of Tarski, a monotone map of a complete lattice has exactly one fixed point
if and only if each of its fixed points lies below each of its pre-fixed points, which is the
form of the hypothesis that the proof uses. This is where completeness enters, and it cannot be
dropped. On $\R$ with $\low=-1$, let one loop send $t<0$ to $t-1$ and $t\ge 0$ to $t/2$. Each
positive iterate has the single fixed point $0$, and the max-equation has the two solutions
$-1$ and $0$.

\begin{example}[Max-plus eigenvectors]\label{ex:maxplus}
For translations of $[-\infty,\infty]$ the max-equations read
$x_v=\max(\low_v,\max_e (x_{\src(e)}+d_e))$, and a tight closed walk through finite values
has weight zero. A real eigenvector $\varphi$ with eigenvalue $\lambda$, one with
$\max_e(\varphi_{\src(e)}+d_e)=\lambda+\varphi_v$ at every vertex $v$, becomes a solution with
$\low=-\infty$ once $\lambda$ is subtracted from every weight, and its tight closed walks have
mean weight $\lambda$ in the original weights. \Cref{thm:generation} thus says that $\varphi$ is determined by its
values at the \emph{critical} vertices, those on a nonempty closed walk of mean weight
$\lambda$. This is the form taken here by the classical description of a max-plus
eigenspace as generated by the critical columns of the Kleene
star~\cite{CuninghameGreen1979,BCOQ1992,Butkovic2010}.
\end{example}

\begin{example}[Saturating feedback]\label{ex:latch}
Let every fiber be $[0,1]$ and every edge map a saturating amplifier
$\Tr_e(t)=\min(1,a_et+b_e)$ with $a_e,b_e\ge 0$. A composite of such maps has the form
$h(t)=\min(\kappa,at+b)$ with $\kappa\in[0,1]$, $b\ge 0$ and $a$ the product of the slopes
along the walk. If $a<1$, the function $h(t)-t$ is continuous and strictly decreasing, so $h$
has exactly one fixed point. Hence, when the
slopes multiply to less than $1$ around every cycle, \cref{cor:uniqueness} applies and the network has a single equilibrium: this is a small-gain condition. A loop with
slope above $1$ behaves differently. For one vertex with the loop $t\mapsto\min(1,2t)$ and
$\low=0$, the max-equation has the two solutions $0$ and $1$. The first is the least lax
section. The second is held up by the tight loop at the fixed point $1$ of its holonomy, as
\cref{thm:generation} says it must be: the loop is a latch.
\end{example}

%% file: figures/lasso.tex
\begin{tikzpicture}[x=1cm,y=1cm]
\begin{scope}
  \node[vertex] (z) at (0,-0.1) {$z$};
  \node[vertex] (a) at (1.6,-0.1) {$v_2$};
  \node[vertex] (b) at (3.2,-0.1) {$v_1$};
  \node[vertex] (v) at (4.8,-0.1) {$v$};
  \draw[tight] (z) -- node[above,lbl] {tight} (a);
  \draw[tight] (a) -- (b);
  \draw[tight] (b) -- (v);
  \node[lbl] at (0,-0.7) {$x_z=\low_z$};
  \node[vertex] (o) at (4.8,1) {};
  \draw[edge,gray!70] (o) -- node[right,lbl] {not tight} (v);
\end{scope}
\begin{scope}[xshift=8.4cm]
  \node[vertex] (z) at (0,0) {$z$};
  \node[vertex] (p) at (-1.3,0.95) {};
  \node[vertex] (q) at (-1.3,-0.95) {};
  \node[vertex] (a) at (1.6,0) {$v_1$};
  \node[vertex] (v) at (3.2,0) {$v$};
  \draw[tight] (z) -- (p);
  \draw[tight] (p) -- (q);
  \draw[tight] (q) -- (z);
  \draw[tight] (z) -- (a);
  \draw[tight] (a) -- (v);
  \node[lbl] at (0.55,-0.7) {$z\in S(x)$};
\end{scope}
\end{tikzpicture}

%% file: sections/further.tex
\section{Summary and outlook}\label{sec:further}

\Cref{tab:summary} collects the answers of \cref{sec:exact,sec:lax,sec:closedwalks,sec:generation}.

\begin{table}[!ht]
\centering
\small
\renewcommand{\arraystretch}{1.3}
\begin{tabular}{@{}>{\raggedright\arraybackslash}p{0.31\linewidth}>{\raggedright\arraybackslash}p{0.48\linewidth}>{\raggedright\arraybackslash}p{0.15\linewidth}@{}}
\toprule
Setting & Statement & Result \\
\midrule
Sections; $b$ reaches every vertex &
  a section with $x_b=p$ exists exactly when parallel walks from $b$ agree on $p$ &
  \cref{thm:rooted} \\
\quad and injective returns &
  \dots\ exactly when every holonomy at $b$ fixes $p$ & \cref{prop:returns} \\
Flat transports &
  edge maps inside a strongly connected component are bijections; on a strongly connected
  graph the sections correspond to the points of $\Fib_b$ &
  \cref{thm:flat}, \cref{cor:flat-sections} \\
\midrule
Lax sections; complete lattices, monotone maps &
  the least lax section above $\low$ is the least fixed point of $\Bell_\low$, and a join over
  walks when the edge maps preserve nonempty joins & \cref{thm:least} \\
\quad and all joins preserved &
  a lax section with $x_b=p$ exists exactly when $p$ is a pre-fixed point of every holonomy at
  $b$ & \cref{thm:synchronized} \\
\midrule
Translations; finitely many edges &
  a mixed section exists exactly when no closed walk of $\ladj{G}$ has positive weight &
  \cref{thm:translations} \\
Affine maps &
  every holonomy can have a pre-fixed point while no lax section exists &
  \cref{ex:two-loops} \\
Chains, monotone maps; finitely many edges &
  a lax section exists exactly when intervals in the residues can be chosen so that every
  path passes its test; for convex maps, the residues themselves &
  \cref{thm:residues} \\
\midrule
Chains, monotone maps; finitely many edges &
  every solution of the max-equations is recovered, in $|E|$ rounds, from $\low$ and its
  values on its tight closed walks, which are holonomy fixed points; on complete chains it is
  unique when the holonomy of every cycle has a unique fixed point &
  \cref{thm:generation}, \cref{cor:uniqueness} \\
\bottomrule
\end{tabular}
\caption{What closed walks determine.}
\label{tab:summary}
\end{table}

The theory above underlies further work on \emph{networks}: monotone transports on a finite graph
whose fibers are all the chain $[0,\infty]$, whose least solution is the least lax section
$\least{\low}$ of \cref{thm:least}. None of it is proved or used here; the results are recorded
with their hypotheses and status in the repository of the library~\cite{Multitubes}.

\paragraph{Exact computation.}
For M\"obius edge maps $y\mapsto(ay+b)/(cy+d)$ with $a,b,c\ge0$, $d>0$ and $ad\ge bc$, possibly
clamped between two constants, and with all the numbers describing the network rational (the
coefficients, the clamping constants and the lower data), every finite value of the least
solution has the form $p+q\sqrt r$ with $p$, $q$ and $r$ rational. The least solution is computed
exactly with polynomially many arithmetic operations, by a parametric search whose test is the
Bellman--Ford algorithm run backwards on upper bounds, through upper adjoints of the edge maps
once a bottom element is adjoined to every fiber to record failure; a map positive at $0$ has no
upper adjoint on $[0,\infty]$. For affine maps this is the monotone case of linear inequalities
with two variables per
inequality~\cite{AspvallShiloach1980,Megiddo1983,CohenMegiddo1994,HochbaumNaor1994}, and least
solutions of maxima of order-concave maps are also computed by strategy
improvement~\cite{GawlitzaSeidl2007,GawlitzaSeidl2014}, with an exponential bound on the number of
iterations. The same least solutions give the exact interval semantics, with no widening, of loops
that apply an affine or M\"obius map with nonnegative rational coefficients to a single variable
and whose guards compare a variable with a
constant~\cite{Costan2005,GawlitzaSeidl2007CSL,GawlitzaSeidl2011,MonniauxSeidl2026,SuWagner2005,LerouxSutre2007,GawlitzaEtAl2009}.
The correctness of the test, the form of the values and the exactness of the interval semantics
are formalized; the operation counts are proved on paper and tested.

\paragraph{Which solution.}
For continuous concave maps, \cref{thm:generation} becomes a selection principle among the
solutions: under a nondegeneracy condition on tight closed walks, at most one finite solution is
stable under the Bellman iteration, and it lies above every other finite solution. On lattices,
generation holds again with sets of edges, \emph{joint supports}, in place of tight edges, which
answers the example on the subsets of $\{1,2\}$ after \cref{thm:generation}. Both are formalized.

\paragraph{Two players.}
With minima at some vertices the equations describe a game. Deciding whether the least solution of
a network of affine maps $y\mapsto ay+b$ with positive rational $a$ and $b$ is finite is
polynomial-time equivalent to solving mean-payoff games~\cite{ZwickPaterson1996}, as are the
finiteness of earliest schedules under AND/OR precedence
constraints~\cite[Lemma~7.5]{MohringSkutellaStork2004} and the emptiness of tropical
polyhedra~\cite[Corollary~3.7]{AkianGaubertGuterman2012}. The correctness of the reductions is
formalized, with values of positional strategies in place of game values, and their running time
is proved on paper.

%% file: sections/related.tex
\section{Related work}\label{sec:related}

\paragraph{Gain graphs.}
Signed graphs~\cite{Harary1953,Zaslavsky1982}, gain graphs~\cite{Zaslavsky1989} and voltage
graphs~\cite{Gross1974} label edges by elements of a group and let every edge be traversed
backwards with the inverse label, as do synchronization problems, where again a switching
exists exactly when every holonomy is trivial~\cite[Corollary~2.7]{GaoBrodzkiMukherjee2021}. In a
groupoid a diagram commutes exactly when it commutes around the cycles of its underlying
graph~\cite[Theorem~11.2]{Kainen2012}. \Cref{cor:switching} needs neither inverses nor backward
edges, only that every edge lie on a closed walk, and
\cref{thm:flat} is the statement for maps between sets that differ from vertex to vertex. For
such maps, the path-invariant map networks of Zhang et al.\ ask that any two parallel walks compose to the same map~\cite{ZhangEtAl2019}; with the identity loop they place at every vertex,
this includes flatness.

\paragraph{Sheaves and representations.}
A transport is a representation of a quiver in sets. For linear representations, Seigal,
Harrington and Nanda~\cite{SeigalHarringtonNanda2022} compute the space of sections, and their
introduction names the two exact constraints of \cref{fig:miniatures}\textup{(b)}
and~\textup{(c)}; a linear system always
has the zero section, so the question there is the size of the solution space and not
existence. Cellular sheaves of vector spaces on graphs have sections given by the kernel of a
Laplacian~\cite{HansenGhrist2019}. For sheaves of lattices, Ghrist and
Riess~\cite{GhristRiess2022} characterize sections as the post-fixed points of an
order-preserving Laplacian, and Riess~\cite[\S~7.2]{Riess2022} defines transport along the walks
of the underlying graph and the holonomy at a vertex to prove that characterization. That is the closest
antecedent of our definitions. It concerns undirected graphs and transports built from adjoint
pairs, and contains no existence criterion in terms of closed walks.

\paragraph{Path problems and program analysis.}
The algebraic path problem~\cite{Carre1971,Lehmann1977,Tarjan1981,GondranMinoux2008} computes
joins over walks for labels in one semiring. \Cref{thm:least} is its counterpart for monotone edge maps
between fibers that may differ from vertex to vertex, which is the setting of data-flow
analysis~\cite{Kildall1973,KamUllman1977} and abstract
interpretation~\cite{CousotCousot1977}; there the theorem is well known. So is the reversal of an edge in \cref{sec:translations}: an analysis is run backwards by replacing each transfer
function with an approximate inverse, and the functions that can be inverted with no loss of
information are the components of Galois connections~\cite[\S~3]{HughesLaunchbury1994}. Leroux
and Sutre reach the least solution above any starting point by alternating $m+1$ rounds of iteration, $m$ the number of constraints, with an exact solution of a cycle of the graph that
records which constraint last raised each variable~\cite{LerouxSutre2007}; their maps of the
extended integers increase strictly between their extreme values, which excludes maxima and
minima. \Cref{thm:generation}\textup{(d)} bounds the rounds for every solution, not only the
least.

\paragraph{Two variables per inequality, and flows with gains.}
Difference constraints are the inequalities with one variable on each side and unit
coefficients; Shostak attributes their cycle test to V.~Pratt~\cite[\S~4]{Shostak1981}.
Monotone systems of linear inequalities with two variables per inequality are the affine case
of lax sections (\cref{ex:affine}). The theory of such systems, monotone or not, is built on the composition of affine bounds along paths and
cycles~\cite{Shostak1981,AspvallShiloach1980,Megiddo1983,CohenMegiddo1994,HochbaumNaor1994},
and Cohen and
Megiddo state for affine maps that a cycle constrains a variable through the fixed point of
its composite. The linear programming dual is the theory of flows with
gains~\cite{Jewell1962,Truemper1977,Wayne2002}. How this literature meets the obstruction of
\cref{ex:two-loops} is recalled after the example.

\paragraph{Constraint satisfaction.}
In a network of constraints, values propagate from a set of root variables along functional
constraints, and if the network is \emph{pivot consistent}, every consistent assignment of the
roots extends to a solution~\cite[Theorem~1]{David1995}. That is a local condition, sufficient
for all root values at once; \cref{thm:rooted} is necessary and sufficient for one value at one
root.
On finite chains, each of the constraints $\Tr_e(x_u)\le x_v$, $x_v\le\Tr_e(x_u)$ and
$\Tr_e(x_u)=x_v$ with $\Tr_e$ monotone is closed under componentwise maxima and
minima~\cite[Proposition~3.4]{JeavonsCooper1995}, as are the solutions of monotone systems with
two variables per inequality, which among polyhedra are exactly those with this
property~\cite[Theorem~14]{Veinott1989}. For such constraints arc consistency decides whether a
solution exists, and the least values that survive it form the least solution: Van Hentenryck,
Deville and Teng show this for increasing linear
maps~\cite[Theorem~35]{VanHentenryckDevilleTeng1992}, and Jeavons and Cooper, by the dual of their theorem for maxima, for all constraints closed under minima~\cite[Theorem~4.2]{JeavonsCooper1995}.
Path consistency
moreover leaves a minimal and decomposable
network~\cite{vanBeekDechter1995,DevilleBaretteVanHentenryck1999}. \Cref{thm:least}, applied after the reversal of \cref{sec:translations}, is the counterpart on complete lattices. On a chain without a top, such as $\R$, the domains can
shrink forever, and \cref{thm:residues} determines existence instead.

\paragraph{Max-plus algebra and dynamic programming.}
The max-equations of \cref{sec:generation} with translations are the equations of max-plus
linear algebra~\cite{CuninghameGreen1979,BCOQ1992,Butkovic2010}, where critical cycles play the
role of our tight closed walks. There every solution of $x=Ax\oplus b$ is the least solution
joined with an eigenvector~\cite{Krivulin2006}, \cite[Theorem~3.2]{ButkovicSchneiderSergeev2012},
and an eigenvector is the least extension of its values at the critical
vertices~\cite[Proposition~2]{DhingraGaubert2006}: this is \cref{thm:generation} for
translations. In dynamic programming the zero-cost loop of Bellman's equation $J=\min\{b,J\}$
makes its solutions the interval $(-\infty,b]$, and conditions on the costs of cycles give
uniqueness~\cite[\S\S~3.1.1, 3.5]{Bertsekas2022}. For the critical eikonal equation on networks,
whose solutions are not unique, each solution is determined by its values at the vertices of
closed walks of weight zero~\cite[Theorem~6.21]{SiconolfiSorrentino2018}.

\paragraph{Nonlinear monotone maps.}
Fixed points of nonlinear monotone maps are studied under homogeneity or
nonexpansiveness~\cite{Gunawardena2003,GaubertGunawardena2004}. For convex homogeneous maps an
eigenvector is again determined by its values on a critical
graph~\cite[Theorem~3.4]{AkianGaubert2003}. For order-preserving nonexpansive maps of $\R^d$,
a fixed point that is locally least is the least
one~\cite[Theorem~3.2]{AdjeGaubertGoubault2014}, and a fixed point is the only one if the map
has a semidifferential there that fixes
only~$0$~\cite[Theorem~6.1]{AkianGaubertNussbaum2016}.
Small-gain theory~\cite{KarafyllisJiang2011,Ruffer2016} asks that the holonomy of every
nonempty closed walk send each $t>0$ below $t$.
For continuous max-preserving maps of $[0,\infty)^n$ that fix $0$,
R\"uffer shows that it is enough to ask this of the cycles, and that the join $\bigvee_k A^kx$
over the powers of such a map $A$ is attained by the first $n$ of them~\cite{Ruffer2016}.
\Cref{cor:uniqueness} is a statement of the first kind and \cref{thm:generation}\textup{(d)}
one of the second. Two results come closer. For the maximum problem with nondecreasing maps
of $\R$ and one source of given value, Serafini shows by examples that solutions other than the
optimal path values come from nonempty closed walks whose holonomy has a fixed point, and
proves, by tracing tight edges backwards, that every solution consists of the optimal path
values when the holonomy of every nonempty closed walk sends every point strictly below
itself~\cite[Theorem~9]{Serafini2006}; this is part~\textup{(c)} when, by part~\textup{(a)},
$S(x)$ is empty. Pozza and Siconolfi study a discrete equation that comes from discounted
Hamilton--Jacobi equations on networks~\cite[Proposition~7.4]{PozzaSiconolfi2021}: in the order dual
of our setting, on $\R$, with continuous maps $f$ for which $f(t)-t$ strictly decreases, the
unique solution is carried along paths from the vertices where it is a fixed point of
the holonomy of a nonempty closed walk, by the argument of part~\textup{(b)}.
\Cref{thm:generation} differs from these results and those of the previous paragraph in
what it assumes: no linearity, convexity or homogeneity, no continuity or contraction, and no
condition on the cycles. Those describing every solution concern translations, linear maps
or convex homogeneous maps.

%% file: sections/formalization.tex
\section{Formalization}\label{sec:formalization}

The results of
\cref{sec:intro,sec:transports,sec:exact,sec:lax,sec:closedwalks,sec:generation} are formalized in
Lean~4~\cite{MouraUllrich2021} on top of mathlib~\cite{mathlib2020}, as part of the library
\emph{Multitubes}~\cite{Multitubes}, named after the tubes of \cref{fig:transport}. The file
\href{https://github.com/elazarg/multitubes/blob/\leancommit/Paper.lean}{\path{Paper.lean}} of
the repository, at commit \texttt{\leancommit}, restates the statements of this paper in the
order of the text and under their numbers, together with the claims made in its examples,
counterexamples and remarks, and proves each from the library. It checks every definition of
the paper against the library's, and checks that the statements depend on no axioms beyond the
three that mathlib uses throughout (\path{propext}, \path{Classical.choice},
\path{Quot.sound}). Sentences that read a statement in a special case or in the vocabulary of
another field, such as the classical cases of \cref{thm:translations}, are not restated.

The formal development follows the paper closely. A graph is a pair of maps
$\src,\tgt\colon E\to V$ between arbitrary types, a walk is a term of a type indexed by its two
endpoints, so that the walk map $\Tr_w\colon \Fib_u\to \Fib_v$ is well typed by construction,
and the fibers form a family of types indexed by the vertices. No class of well-behaved
transports is fixed in advance: monotonicity, preservation of joins, the existence of adjoints
and the finiteness of the edge set are hypotheses of the individual theorems, each of which
assumes what its proof uses. Some formal statements are therefore more general than the printed
ones, and \path{Paper.lean} states them in that generality: \cref{thm:classical} holds for
weights in a linearly ordered commutative monoid with cancellation, and parts \textup{(a)}--\textup{(c)} of \cref{thm:generation} in the generality noted after
its proof.

The library also contains what this paper leaves out: transports by relations, quantitative
forms of the cycle criterion, and the theory of networks of \cref{sec:further}.